\documentclass[twoside,11pt]{article}

\usepackage{blindtext}

\usepackage[preprint]{jmlr2e}
\usepackage{xspace}
\usepackage{tabularx,threeparttable} 

\usepackage{xcolor}
\usepackage{hyperref}

\definecolor{linkblue}{HTML}{174A75}

\hypersetup{
    colorlinks=true,
    linkcolor=linkblue,
    citecolor=linkblue,
    urlcolor=linkblue
}

\newcommand\Mark[1]{\textsuperscript#1}

\usepackage{lastpage}
\jmlrheading{??}{??}{1-\pageref{LastPage}}{12/26}{??}{??}{Couronné et al.}

\ShortHeadings{PANAME: Privacy Auditing of AI Models}{Couronné et al.}
\firstpageno{1}

\begin{document}

\newcommand{\paname}{\textsc{Paname}\xspace}

\title{PANAME: An Open-Source Library\\ for Evaluating
the Privacy of AI Models}

\author{\name Raphaël Couronné\Mark{4}, \name Nicolas Berkouk\Mark{2}, \name Benoît Marion\Mark{4}, \name Aurélien Bellet\Mark{3}, \name Antoine Boutet\Mark{3}\Mark{,}\Mark{5}, \name Patrick Bordes\Mark{2}, \name Hanene Brachemi Meftah\Mark{3}, \name Tudor Cebere\Mark{3}, \name Nicolas Charbonnier\Mark{1}, \name Mathieu Dagréou\Mark{3}, \name Thomas Darricau\Mark{4}, \name Gohar Dashyan\Mark{4}, \name Romain Darous\Mark{2}, \name Gaspard Defréville\Mark{4}, \name Cédric Eichler\Mark{3}\Mark{,}\Mark{6}, \name Micha Gorelick\Mark{3}, \name Corentin Larroche\Mark{1}, \name Etienne 
Maheux\Mark{4}, \name Lucas Magnana\Mark{3}, \name Hugo Mania\Mark{1}, \name Mohamed Maouche\Mark{3}, \name César Pichon\Mark{3}, \name Javier Rojas Balderrama\Mark{3}\Mark{,}\Mark{7}, \name Tom Seimandi\Mark{4}, \name Lucas Serrano\Mark{4}\\ 
%\name Author One \email one@stat.washington.edu \\
       \addr \Mark{1}ANSSI, \Mark{2}CNIL\thanks{The views and opinions expressed in this article are those of the authors and do not necessarily reflect the official policy or position of the CNIL.}, \Mark{3}Inria, \Mark{4}PEReN, \Mark{5}Insa-Lyon, \Mark{6}Insa-CVL, \Mark{7}Univ de Rennes, CNRS\\
       \email paname@inria.fr
 %      \AND
%       \name Author Two \email two@cs.berkeley.edu \\
%       \addr Division of Computer Science\\
%       University of California\\
%       Berkeley, CA 94720-1776, USA
%       \AND
  %     \name Author Two \email two@cs.berkeley.edu \\
   %    \addr Division of Computer Science\\
    %   University of California\\
     %  Berkeley, CA 94720-1776, USA}
}
\editor{}

\maketitle

\begin{abstract}%   <- trailing '%' for backward compatibility of .sty file
We introduce \paname (Privacy AuditiNg of AI ModEls), an open-source Python library to evaluate the privacy of AI models. \paname provides a unified and modular framework based on model wrappers, supporting models accessed locally or remotely through APIs, across different frameworks and tasks. Currently, it implements extraction methods such as membership inference and data reconstruction, covering a wide range of threat models and adversarial capabilities. The library also provides a standardized audit workflow: model integration, dataset specification, attack execution, risk measurement, and report generation. By promoting reusable implementations and reproducible evaluations, \paname aims to support both research on privacy attacks and the practical assessment of AI models by organizations, including in the context of compliance with data protection regulations. We also seek to foster an active community of contributors to expand the library with new extraction methods and ensure that it remains up to date.
\end{abstract}


\section{Introduction}

The increasing use of personal data to develop and train artificial intelligence (AI) models raises important questions regarding the privacy of training data, as models may memorize specific training examples and inadvertently leak sensitive information. Such privacy risks have been demonstrated across different model architectures and learning tasks, through attacks such as membership inference \citep{shokri2017membership} and data reconstruction \citep{fredrikson2015model}. Although these risks can arise even in conventional machine learning models \citep{Paige2021b}, they are further compounded by the scale and complexity of modern AI systems, particularly large language models (LLMs) \citep{carlini2021extracting,nasr2025scalable,barbero2025extracting, hayes2025strong} and other generative models \citep{DBLP:conf/uss/CarliniHNJSTBIW23}, which are trained on increasingly large and diverse datasets.

From a scientific perspective, numerous techniques have been proposed to investigate the information that can be inferred or extracted from trained models \citep{10.1145/3624010}. However, the diversity of privacy attacks, threat models, and evaluation protocols makes it difficult to compare results and reproduce experiments. Moreover, applying these techniques across different models remains challenging, as models may rely on different ML frameworks or only be accessible through remote APIs, often requiring model-specific implementations. At the same time, organizations developing AI systems using personal data, including companies, hospitals, and research institutions, need practical tools to assess potential information leakage. This need is also reflected in the regulatory context: in its \href{https://www.edpb.europa.eu/news/edpb-opinion-on-ai-models-gdpr-principles-support-responsible-ai}{Opinion 28/2024}, the European Data Protection Board (EDPB) states that assessing whether an AI model trained on personal data can be considered anonymous under the General Data Protection Regulation (GDPR) should most of the time include technical tests designed to assess leakage, such as membership inference and data reconstruction attacks.\looseness=-1

To address both needs, the French National Institute for Research in Digital Science and Technology (Inria), the French Data Protection Authority (CNIL), the Center of Expertise for Digital Platform Regulation (PEReN), and France's Cybersecurity Agency (ANSSI) jointly developed \href{https://github.com/paname-lib}{\paname} (Privacy AuditiNg of AI ModEls). \paname is an open-source Python library that provides a unified framework for evaluating information leakage from AI models. It helps researchers implement and compare state-of-the-art attacks, while providing practitioners with reusable tools to evaluate privacy risks and support compliance with data protection regulations, with lower implementation and compute overhead.

\paragraph{Comparison with existing software.}
Several open-source libraries implement privacy attacks to audit AI models, including \href{https://github.com/privacytrustlab/ml_privacy_meter/}{Privacy Meter}, \href{https://github.com/trailofbits/PrivacyRaven}{PrivacyRaven}, \href{https://github.com/trusted-ai/adversarial-robustness-toolbox}{Adversarial Robustness Toolbox (ART)}, \href{https://github.com/iamgroot42/mimir}{MIMIR}, \href{https://github.com/facebookresearch/PrivacyGuard}{Privacy Guard}, and \href{https://github.com/aidotse/LeakPro}{LeakPro}. However, they differ in their supported model backends, data modalities, attack implementations, and auditing workflows, resulting in fragmented and heterogeneous coverage. \paname addresses this gap by providing a unified, extensible framework that combines broad attack coverage with support for diverse model backends, including remotely hosted models. It is also designed for industrial auditing scenarios, notably through its support for precomputed audit signals and externally trained proxy models, which allow practitioners to conduct audits using resources available within their own infrastructure. Together, these features aim to make privacy auditing more standardized, accessible, and practical for both researchers and industrial stakeholders.\looseness=-1

\section{Background}
\label{sec:back}

This section introduces key concepts underlying privacy risks from AI model memorization. It presents the main families of privacy attacks targeting a model's training data, then discusses threat models defining the adversary's access and prior knowledge.

\subsection{Privacy attacks}
\label{sec:extraction}

There are three main families of privacy attacks that seek to extract information about a model's training data: membership inference, data reconstruction, and attribute inference.

\paragraph{Membership inference.} Membership inference attacks aim to determine whether a specific data point (e.g., a medical record) was used to train a model \citep{shokri2017membership,carlini2022membership}. They exploit differences in model behavior between training and unseen data. Revealing an individual's presence in a sensitive dataset can itself constitute a privacy violation. Moreover, as a minimal form of information leakage, membership inference provides a lower bound on privacy leakage and is often used as a component of attacks that aim to recover more detailed information about training data.

\paragraph{Data reconstruction.} Data reconstruction attacks aim to recover (or approximate) training data from the model %Data reconstruction attacks aim to recover part of the training data, or an approximation of it, from the information retained by the model 
\citep{fredrikson2015model,Paige2021b,DBLP:conf/nips/HaimVYSI22,DBLP:conf/uss/CarliniHNJSTBIW23,nasr2025scalable}. Starting with little or no prior information about the training data, the adversary exploits the model's outputs or internal representations to identify and reconstruct data that it has memorized.%\looseness=-1

\paragraph{Attribute inference.} Attribute inference attacks assume that the adversary already possesses partial information about an individual represented in the training data. They exploit the model's learned information to infer additional, potentially sensitive attributes that are unknown to the adversary.

\subsection{Threat models}
\label{sec:threat}

Threat models characterize the assumptions under which privacy attacks are conducted, particularly regarding the adversary's access to the target model and prior knowledge of its training data. Regarding model access, black-box attacks assume that the adversary can only interact with the model through its public interface, observing its outputs (and possibly associated confidence scores), whereas white-box attacks assume access to internal information such as the model architecture, parameters, or gradients. Black-box access is typical of commercial API-hosted models, while white-box access is possible for openly available or locally deployed models.
The adversary's prior knowledge of the training data is another important dimension. It may range from no prior knowledge to access to auxiliary data sharing the same distribution, or even partial or complete knowledge of the training dataset. These assumptions can substantially influence attack effectiveness.

Other relevant dimensions include the adversary's computational resources and prior knowledge of the target model's training procedure.

\section{PANAME: Privacy AuditiNg of AI ModEls}
\label{sec:paname}

\paragraph{Overview and architecture.} \paname is an open-source Python library, released under the MIT license, for auditing privacy risks in AI models. Its central design principle is to provide a unified and modular framework for implementing privacy attacks across different target models. To achieve this, \paname relies on an abstraction layer based on model wrappers, which standardizes interactions with target models and the processing of their outputs. Each wrapper defines how data is submitted to the model and how the signals needed by the attacks are exposed to the auditing methods. This abstraction accommodates heterogeneous models, whether accessed locally or remotely through an API, and built with different frameworks or serving different tasks. \paname provides built-in wrappers for a wide range of models and serving frameworks, including OpenAI, vLLM, GGUF, Hugging Face, TorchClassifier, ONNX, and scikit-learn. These wrappers support different tasks, including text generation, token classification (e.g., named entity recognition), classification, and regression. Users can also integrate custom models by implementing their own wrappers. This Bring Your Own Wrapper design principle makes \paname readily extensible and adaptable to the rapidly evolving landscape of model architectures, frameworks, and serving technologies, without requiring changes to the auditing methods themselves.

In addition to this model abstraction, \paname standardizes the auditing process into five steps: (1) connecting the target model through a wrapper and defining the observable signals; (2) specifying the audit datasets, including auxiliary data when required; (3) selecting and executing the attack technique and its associated training procedure; (4) defining the metrics used to quantify privacy risks; and (5) generating an evaluation report. This common workflow separates model-specific interactions via intermediate signals from the implementation of attack techniques and risk metrics, facilitating their reuse across different models and auditing scenarios. It is designed to support both research and industrial applications, while reducing implementation effort and promoting reproducible evaluations.

\paragraph{Attack coverage and threat models.} \paname currently focuses primarily on membership inference, with 14 implemented attacks covering different threat models, computational costs, and types of target models. These include both model-agnostic and LLM-specific techniques based on different attack strategies, such as direct model queries, input perturbations, and proxy (or shadow) models. Depending on the method, attacks can exploit predicted labels, confidence scores, loss values, token-level probabilities, or internal signals such as gradients. The choice of attack depends on the assumed threat model, particularly the adversary's access to the target model, prior knowledge of the training data and the model's training procedure, and computational capabilities. Accordingly, \paname supports a range of scenarios, from limited black-box access, such as querying a remote API for predicted labels, to more demanding settings involving access to internal model signals, in-distribution auxiliary data, and trained proxy models.

Beyond membership inference, the library also incorporates data reconstruction techniques against predictive models \citep{DBLP:conf/sp/BalleCH22}, language models \citep{carlini2021extracting,hayes-etal-2025-measuring} and diffusion models \citep{DBLP:conf/uss/CarliniHNJSTBIW23}.

By combining these attacks and allowing users to vary the assumptions underlying the threat-model, \paname enables the evaluation of privacy risks across a broad range of adversarial scenarios. In particular, evaluating increasingly knowledgeable and capable adversaries can help investigate privacy leakage under specified assumptions, which is relevant for assessing models before deployment and supporting compliance self-assessment.

\section{Future Work}
\label{sec:end}

\paname will continue to benefit from strong development support, with future work focusing on expanding attack coverage, automating privacy audits, and fostering an open contributor community. We plan to consolidate data reconstruction attacks behind a unified API, extend support to attribute inference attacks, and develop automated audit workflows that select and configure relevant attacks based on the assumed threat model, optimize the reuse of computations and signals, and generate comprehensive reports.
We also aim to establish an open governance model that encourages contributions beyond the initial stakeholders. Building an active community %across research and industry 
will be essential to integrating new state-of-the-art methods, %keeping the library up to date, 
and promoting its adoption among practitioners and compliance stakeholders.

\newpage

\subsection*{Acknowledgments}

This work is supported by INESIA, the French Institut National pour l'Évaluation et la Sécurité de l'IA, the ANR Project by France 2030 ANR-25-APEV-0001, ANR 22-PECY-0002
IPOP (Interdisciplinary Project on Privacy) project of the Cybersecurity PEPR, and ANR-22-PESN-0014 project of the Digital Health PEPR under the France 2030 program.

%\appendix
%\section{}
%\label{app:theorem}

\vskip 0.2in
\bibliography{sample}

\end{document}